\documentclass[conference]{IEEEtran}
\IEEEoverridecommandlockouts

\usepackage{graphicx} 
\usepackage{amsfonts}
\usepackage{booktabs}
\usepackage{float}   
\usepackage[most]{tcolorbox}
\usepackage{hyperref}
\newtcolorbox{todobox}{
    colback=yellow!10,
    colframe=red!60!black,
    title=\textbf{TODO / Discussion Notes},
    breakable,
    boxrule=0.8pt,
    arc=2pt
}

\title{A Verifiable Agentic Shuttling-Based Quantum Compiler for Reconfigurable Atom Arrays with Neutral-Atom MLIR

 }
\author{\IEEEauthorblockN{Anonymous Author(s)}
\IEEEauthorblockA{Affiliation withheld for review}
\\[1.5em]} 
\author{
\IEEEauthorblockN{
Khushboo Qayyum\textsuperscript{1},
Abhoy Kole\textsuperscript{1},
Muhammad Hassan\textsuperscript{1,2},
Rolf Drechsler\textsuperscript{1,2}
}
\IEEEauthorblockA{
\textsuperscript{1}Cyber-Physical Systems,
DFKI GmbH, 28359 Bremen, Germany\\
\textsuperscript{2}Institute of Computer Science,
University of Bremen, 28359 Bremen, Germany\\
\{khushboo.qayyum, abhoy.kole\}@dfki.de,
\{hassan, drechsler\}@uni-bremen.de
}
}
\date{August 2026}

\begin{document}

\maketitle
\vspace{1em}
\thispagestyle{plain}
\pagestyle{plain}

\begin{abstract}
Neutral-atom quantum computing based on reconfigurable atom arrays (RAAs) has emerged as a promising platform for scalable quantum computation, offering large atom arrays, high-fidelity operations, and reconfigurable connectivity. Unlike fixed-connectivity architectures, RAAs can physically relocate atoms to bring interacting qubits within the required Rydberg interaction range, reducing the need for SWAP-based routing. This flexibility, however, introduces interdependent compilation decisions involving atom placement, SLM--AOD transfer, movement, and gate scheduling. Efficiently coordinating these decisions while preserving circuit dependencies and hardware constraints remains a key challenge for neutral-atom compilation.

In this paper, we propose a verifiable agentic compilation framework that uses large language model (LLM) agents to synthesize shuttling mappings from circuit structure and neutral-atom hardware constraints. We further introduce a Neutral-Atom MLIR (NA-MLIR) dialect that explicitly represents architecture-specific operations, including atom placement, SLM--AOD transfer, movement, Raman operations, and Rydberg interactions. Since LLM-generated mappings cannot be assumed correct by construction, a deterministic verifier checks logical dependencies, atom mapping and movement, and hardware-compliant gate execution, returning detected violations for resynthesis. We evaluate the framework on QASMBench circuits against established neutral-atom compilers in terms of fidelity, execution delay, and atom-movement overhead. We additionally evaluate the reliability and scalability of the agentic pipeline across different LLMs by analyzing its ability to generate valid compilation results. The results demonstrate the feasibility of combining agentic mapping, architecture-specific intermediate representation, and deterministic verification for hardware-aware neutral-atom compilation.

\end{abstract}
\section{Introduction}
\label{sed:intro}

Reconfigurable neutral-atom arrays have emerged as a promising platform for quantum computing, offering large-scale atom arrays, high-fidelity quantum operations, and dynamically configurable connectivity~\cite{Evered2023,Bluvstein2024}. Unlike fixed-connectivity architectures, neutral-atom systems can physically relocate atoms to bring interacting qubits within the required Rydberg interaction range. This flexibility can reduce the need for SWAP-based routing, but introduces additional compilation decisions involving atom placement, transfer, movement, and gate scheduling~\cite{Atomique,Enola}.

Existing neutral-atom compilers address these decisions using specialized mapping, routing, and scheduling strategies~\cite{Atomique,Enola,10849678}. However, the reconfigurability of the architecture creates a broad design space in which shuttling decisions depend on circuit structure, hardware constraints, and the selected optimization objective. This motivates investigating complementary compilation approaches capable of exploring such structured design choices.

In this work, we investigate the use of large language models (LLMs) for hardware-aware shuttling synthesis. Recent studies have demonstrated the potential of LLMs for quantum compilation, including shuttling compilation for trapped-ion architectures ~\cite{kreppel2026shuttlingcompilertrappedionquantum,
kreppel2026efficientllmgeneratedshuttlingcompilers}. Reconfigurable neutral-atom arrays, however, introduce distinct physical constraints, including SLM--AOD transfers, atom movement, and Rydberg interaction requirements. Furthermore, compilation decisions generated by an LLM cannot be assumed to satisfy these constraints by construction, making deterministic verification an essential part of such a compilation pipeline.

We propose a verifiable agentic compilation framework for reconfigurable neutral-atom arrays. The framework uses an LLM-based agent to synthesize hardware-aware shuttling mappings from structured circuit and hardware information. To represent the resulting physical compilation decisions, we introduce a Neutral-Atom MLIR (NA-MLIR) dialect that captures atom placement, SLM--AOD transfer, movement, and quantum operations. A deterministic verifier subsequently checks logical dependencies, atom mapping and movement, and hardware-compliant execution. Detected violations are returned to the agent for resynthesis, forming a generate--verify--refine compilation loop. We evaluate the framework on QASMBench circuits~\cite{QASMBench} against established neutral-atom compilers and analyze the reliability and scalability of the agentic pipeline across different LLMs.

The main contributions of this work are:
\begin{itemize}
    \item An agentic approach for synthesizing hardware-aware shuttling mappings for reconfigurable neutral-atom arrays.
    \item An NA-MLIR dialect that represents logical operations together with neutral-atom placement, transfer, and movement.
    \item A deterministic verification and feedback mechanism for validating LLM-generated compilation results against circuit and hardware constraints.
    \item An experimental evaluation of compilation quality and agent reliability across different circuits and LLMs.
\end{itemize}

The remainder of this paper is organized as follows. Section~II presents the background and related work. Section~III introduces the proposed agentic compilation framework and NA-MLIR representation. Section~IV describes the deterministic verification framework, and Section~V presents the experimental evaluation. Section~VI concludes the paper.

\section{Background and Related Work}
\label{sec:bac}

\subsection{Neutral-Atom Architecture}

Neutral-atom quantum computers encode qubits in the internal states of individual atoms trapped by optical tweezers. Single-qubit operations are realized using laser- or microwave-driven transitions, whereas two-qubit entangling gates exploit Rydberg interactions between atoms within the required interaction range. In contrast to fixed-connectivity architectures, where non-adjacent two-qubit interactions typically require SWAP-based routing, reconfigurable atom arrays (RAAs) can dynamically modify qubit connectivity by physically relocating atoms, thereby reducing the reliance on SWAP operations~\cite{10.1145/3688391,Atomique}.

A typical RAA consists of static traps generated by a spatial light modulator (SLM) and movable traps controlled by an acousto-optic deflector (AOD)~\cite{Enola}. Atoms residing in SLM traps remain stationary, whereas atoms transferred to AOD traps can be repositioned and subsequently transferred back to SLM traps. This process, referred to as \emph{shuttling}, dynamically changes the spatial configuration of the qubits and enables interacting atoms to be brought within the required Rydberg interaction range. Consequently, placement, atom transfer, movement, and gate scheduling become integral parts of neutral-atom compilation~\cite{Atomique,Enola}.

Neutral-atom architectures can further be organized into monolithic and zonal architectures~\cite{11535023}. In a \emph{monolithic architecture}, qubits share a common reconfigurable array and are locally rearranged to enable the required interactions. In contrast, a \emph{zonal architecture} separates the device into functional regions, such as storage and interaction zones, with atoms transported between these regions. In this work, we focus on monolithic SLM--AOD architectures and explicitly model atom placement, transfer, and shuttling during compilation.

\subsection{Neutral-Atom Compilation and Mapping}

Neutral-atom compilation has recently received increasing attention, with several approaches addressing hardware-specific mapping, routing, and scheduling challenges on reconfigurable atom arrays~\cite{Schmid_2024}. Atomique~\cite{Atomique} jointly considers qubit mapping, atom movement, and gate scheduling, while Enola~\cite{Enola} exploits atom rearrangement to efficiently realize two-qubit interactions. DasAtom~\cite{10849678} employs a divide-and-shuttle strategy that partitions a circuit into directly executable subcircuits and shuttles atoms between successive mappings. More recent approaches have further investigated movement-aware routing~\cite{Gao2025} and routing-aware placement~\cite{11240721} to reduce rearrangement overhead.

These approaches demonstrate the effectiveness of specialized algorithms and heuristics for addressing different aspects of neutral-atom compilation under specific architectural constraints and optimization objectives~\cite{Atomique,Enola,10849678,Gao2025,11240721}. However, the rapidly evolving design space of reconfigurable neutral-atom architectures leaves considerable scope for exploring alternative shuttling strategies across different circuit characteristics, hardware configurations, and optimization objectives.

\subsection{MLIR and LLM-Assisted Compilation}

Multi-Level Intermediate Representation (MLIR) provides an extensible compiler infrastructure in which domain-specific dialects can represent programs at different levels of abstraction and be progressively lowered toward target-specific representations~\cite{lattner2020mlircompilerinfrastructureend}. This extensibility has also been exploited in quantum compilation. McCaskey and Nguyen~\cite{mccaskey2021mlirdialectquantumassembly} introduced an MLIR dialect for quantum assembly languages, while QSSA~\cite{10.1145/3497776.3517772} employs static-single-assignment semantics to represent and optimize quantum programs. More recent MLIR-based quantum toolchains further demonstrate the suitability of MLIR for integrating quantum program representations and compiler transformations~\cite{10.1145/3773656.3773658}.

In parallel, large language models (LLMs) have increasingly been explored for a range of quantum-software tasks, including quantum-code generation~\cite{11250019} and quantum-program understanding and explanation~\cite{10.1145/3674805.3690753}. More recently, their application has expanded toward quantum compilation tasks, including quantum-circuit partitioning~\cite{feris2026aligningquantumoperatorslarge} and shuttling-schedule generation for trapped-ion quantum computers~\cite{kreppel2026shuttlingcompilertrappedionquantum}. More recent work further investigates LLM-generated shuttling compilers for increasingly complex trapped-ion architectures~\cite{kreppel2026efficientllmgeneratedshuttlingcompilers}. These studies highlight the potential of LLMs for hardware-aware quantum compilation beyond conventional quantum-code generation.

However, LLM-assisted shuttling compilation has primarily been explored for trapped-ion architectures, while its application to reconfigurable neutral-atom arrays remains largely unexplored. Neutral-atom compilation introduces distinct hardware constraints associated with SLM--AOD transfers, atom movement, and Rydberg-mediated interactions, motivating the investigation of structured and verifiable LLM-assisted compilation for such architectures.

Existing quantum MLIR frameworks provide structured representations for quantum programs and compiler transformations~\cite{Ittah2024,mccaskey2021mlirdialectquantumassembly,10.1145/3497776.3517772}. These representations, however, do not explicitly capture physical
neutral-atom operations and state, such as SLM--AOD transfers, atom positions, and shuttling. Since such information is required both for hardware-aware compilation and for validating the generated mapping, we introduce an architecture-specific MLIR abstraction that explicitly represents neutral-atom placement and movement semantics.

\begin{figure*}[t!]
    \centering
    \includegraphics[width=\textwidth]{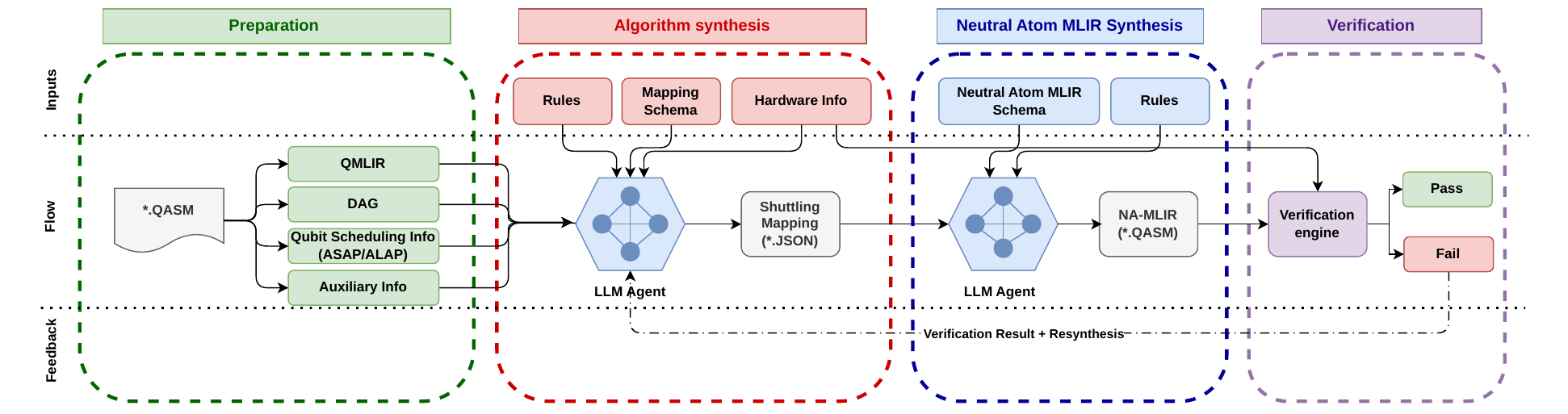}
    \caption{LLM Shuttling Mapping and NA-MLIR Pipeline}
    \label{fig:Pipelines_flow}
\end{figure*}

\section{Agentic Neutral-Atom Compilation}
\label{sed:comp}

Figure~\ref{fig:Pipelines_flow} presents the proposed agentic compilation pipeline. Given an input quantum circuit and a target neutral-atom hardware configuration, the pipeline constructs a hardware-aware shuttling mapping, expresses the resulting compilation decisions in the proposed NA-MLIR dialect, and verifies the generated mapping against the circuit dependencies and hardware constraints. After an initial preparation phase that extracts the circuit's dependency structure and scheduling information, an LLM agent produces the shuttling mapping, deciding how qubits are assigned to atoms and how those atoms are moved between interaction sites.

A second agent then translates this mapping into the NA-MLIR dialect, and the result is passed to a verification engine that checks it against the circuit dependencies and hardware constraints. A passing mapping is accepted as the final output, while a failing one is returned to the agents as feedback for targeted resynthesis, forming a closed loop that iteratively corrects violations and improves the reliability of the generated output.
\subsection{Circuit Preparation and Representation}

Given an input QASM circuit, the front end derives four complementary representations for agentic compilation: (i) QMLIR, (ii) a dependency
DAG, (iii) ASAP/ALAP scheduling information, and (iv) circuit statistics.

The QASM circuit is first lowered to QMLIR, which provides a structured, hardware-independent representation of the quantum operations and their operands. From this representation, a dependency DAG $G_{\mathrm{dep}}=(V,E)$ is constructed, where each vertex $v\in V$ represents a quantum operation and each edge $(v_i,v_j)\in E$ denotes a dependency requiring $v_i$ to precede $v_j$. The DAG therefore captures the circuit's partial order and identifies operations that are potentially executable in parallel.

ASAP and ALAP scheduling are applied to $G_{\mathrm{dep}}$ to determine the earliest and latest dependency-feasible scheduling levels of the operations. For an operation $v$, its scheduling window is defined as
\begin{equation}
    W(v) = [t_{\mathrm{ASAP}}(v),\,t_{\mathrm{ALAP}}(v)],
\end{equation}
which captures its scheduling mobility while preserving the circuit dependencies. The critical path of $G_{\mathrm{dep}}$ additionally characterizes the dependency-constrained circuit depth. 

The resulting information is collectively represented as the circuit context
\begin{equation}
\mathcal{C}_{\mathrm{ctx}} =
\left(
    \mathcal{Q},
    G_{\mathrm{dep}},
    \mathcal{W}_{\mathrm{sched}},
    \mathcal{S}_{\mathrm{circ}}
\right),
\label{eq:circuit_context}
\end{equation}
where $\mathcal{Q}$ denotes the QMLIR representation, $\mathcal{W}_{\mathrm{sched}}=\{W(v)\mid v\in V\}$ denotes the scheduling windows, and $\mathcal{S}_{\mathrm{circ}}$ contains circuit statistics, including the numbers of qubits and gates. This structured context is supplied to the agent together with the neutral-atom hardware specification and compilation constraints for shuttling synthesis.

\subsection{Agentic Shuttling Mapping Synthesis}

Given the circuit context $\mathcal{C}_{\mathrm{ctx}}$ in Eq.~\eqref{eq:circuit_context}, the LLM-based agent $\mathcal{A}$ synthesizes a candidate hardware-aware shuttling mapping as
\begin{equation}
\widehat{\mathcal{M}} =
\mathcal{A}\!\left(
\mathcal{C}_{\mathrm{ctx}},
\mathcal{H},
\mathcal{R},
\mathcal{O},
\Sigma
\right),
\label{eq:agent_mapping}
\end{equation}
where $\mathcal{H}$ is the hardware specification, $\mathcal{R}$ the mapping constraints, $\mathcal{O}$ the optimization objective, and $\Sigma$ the output schema.

The hardware specification is modeled as
\begin{equation}
\mathcal{H} =
(\mathcal{P}_{\mathrm{SLM}},
 \mathcal{P}_{\mathrm{AOD}},
 r_{\mathrm{int}},
 d_{\mathrm{AOD}},
 d_{\mathrm{safe}},
 \mathcal{G},
 \mathcal{T})
\end{equation}
where $\mathcal{P}_{\mathrm{SLM}}$ and $\mathcal{P}_{\mathrm{AOD}}$ are the available SLM and AOD trap locations, respectively; $r_{\mathrm{int}}$, $d_{\mathrm{AOD}}$, and $d_{\mathrm{safe}}$ denote the Rydberg interaction range, minimum AOD separation, and required safe separation, respectively; $\mathcal{G}$ is the supported gate set; and $\mathcal{T}$ contains the relevant hardware timing parameters.

The mapping constraints are represented by
\begin{equation}
\mathcal{R} =
\{
R_{\mathrm{map}},
R_{\mathrm{dep}},
R_{\mathrm{transfer}},
R_{\mathrm{move}},
R_{\mathrm{int}},
R_{\mathrm{stage}}
\},
\end{equation}
where $R_{\mathrm{map}}$ enforces one-to-one logical-to-atom assignment and valid trap occupancy; $R_{\mathrm{dep}}$ preserves the dependency order defined by $G_{\mathrm{dep}}$; $R_{\mathrm{transfer}}$ restricts atom transfers to valid SLM--AOD transitions; $R_{\mathrm{move}}$ enforces movement, AOD-separation, and collision constraints; $R_{\mathrm{int}}$ requires interacting atoms to satisfy the Rydberg interaction range; and $R_{\mathrm{stage}}$ restricts operations to compatible computational stages. Accordingly, a valid candidate mapping $\mathcal{M}$ must satisfy
\begin{equation}
\mathcal{M} \models \mathcal{R}(\mathcal{C}_{\mathrm{ctx}},\mathcal{H}).
\label{eq:mapping_constraints}
\end{equation}

Among mappings satisfying Eq.~\eqref{eq:mapping_constraints}, $\mathcal{O}$ defines the compilation cost, e.g., shuttling overhead, execution latency, or estimated fidelity. Ideally, the target mapping minimizes the selected compilation objective while satisfying all mapping constraints:
\begin{equation}
\mathcal{M}^{*}
=
\arg\min_{\mathcal{M}}
\mathcal{O}(\mathcal{M};\mathcal{H}).
\label{eq:mapping_optimization}
\end{equation}
Rather than solving Eq.~\eqref{eq:mapping_optimization} using a fixed mapping heuristic, the agent uses the circuit context, hardware specification, and mapping constraints to generate the candidate $\widehat{\mathcal{M}}$. In particular, the scheduling information in $\mathcal{C}_{\mathrm{ctx}}$ identifies dependency-compatible interactions, while $\mathcal{H}$ and $\mathcal{R}$ constrain the corresponding atom rearrangements.

Finally, $\Sigma$ defines the machine-readable representation of $\widehat{\mathcal{M}}$. In our implementation, $\Sigma$ specifies a JSON schema for the initial placement, computational stages, atom transfers, movements, and scheduled operations. Thus, $\mathcal{R}$ constrains the semantic validity of the mapping, whereas $\Sigma$ constrains its representation. The generated mapping is subsequently represented in NA-MLIR and checked by the deterministic verifier.

 \subsection{Neutral-Atom MLIR Representation}

 The candidate shuttling mapping $\widehat{\mathcal{M}}$ generated in the preceding stage is translated into a Neutral-Atom MLIR (NA-MLIR) representation by a dedicated LLM agent. Unlike the mapping agent, this agent performs no placement, scheduling, or movement decisions; it translates the schema-conformant mapping into the corresponding NA-MLIR operations. The translation is guided by the NA-MLIR operation definitions and dialect rules, which specify the permitted operations, attributes, and physical-state representation.

NA-MLIR extends the logical circuit representation with operations required to describe its physical realization on the target neutral-atom architecture, including atom initialization and placement, SLM--AOD transfer, movement, Raman operations, and Rydberg interactions. The core operations and their QMLIR counterparts, where applicable, are summarized in Table~\ref{tab:NA_IR_DIALECT_OP}.

\begin{table}[t]
\centering
\caption{Core NA-MLIR operations.}
\label{tab:NA_IR_DIALECT_OP}
\small
\begin{tabular}{l|l|l}
\hline
\textbf{NA-MLIR Op.}           & \textbf{QMLIR}      & \textbf{Semantics} \\ \hline
\texttt{init}                  & \texttt{alloc}      & Initialize/place atom \\
\texttt{transfer}              & --                  & Transfer SLM$\leftrightarrow$AOD \\
\texttt{move}                  & --                  & Move AOD-trapped atom \\
\texttt{raman\_<$g_{1q}$>}     & \texttt{$g_{1q}$}   & Single-qubit operation \\
\texttt{rydberg\_<$g_{2q}$>}   & \texttt{$g_{2q}$}   & Two-qubit interaction \\
\texttt{measure}               & \texttt{measure}    & Qubit measurement \\ \hline
\end{tabular}
\end{table}

To explicitly represent the physical atom state, each atom $a$ is associated with
\begin{equation}
S_t(a)=\left(\tau_t(a),P_t(a)\right),
\qquad
P_t(a)=(x_t,y_t),
\label{eq:na_atom_state}
\end{equation}
where $\tau_t(a)\in\{\mathrm{SLM},\mathrm{AOD}\}$ denotes the trap type and $P_t(a)$ its physical position at compilation step $t$. The \texttt{init} operation establishes the initial physical state, \texttt{transfer} changes the trap type, and \texttt{move} updates the physical position. Raman and Rydberg operations leave these physical-state attributes unchanged.

The resulting NA-MLIR provides a structured representation of both the logical operations and the physical shuttling schedule encoded by $\widehat{\mathcal{M}}$ and is subsequently supplied to the deterministic verification stage.

\section{Verification of Agentic Compilation}
\label{sec:ver}

\subsection{Verification Framework}

Since the candidate mapping $\widehat{\mathcal{M}}$ is synthesized by an LLM-based agent, its correctness cannot be assumed by construction. We therefore introduce a deterministic verifier $\mathcal{V}$ that validates each generated compilation result against a set of deterministic verification conditions $\mathcal{C}_{V}$ before acceptance. Using the circuit context $\mathcal{C}_{\mathrm{ctx}}$ and hardware specification $\mathcal{H}$ defined above, the verifier is formulated as 
\begin{equation}
\mathcal{V}
\left(
\mathcal{C}_{\mathrm{ctx}},
\widehat{\mathcal{M}},
\mathcal{H}
\right)
=
\begin{cases}
\mathrm{Pass}, & \text{all $C \in \mathcal{C}_{V}$ hold},\\
\mathrm{Fail}(\mathcal{E}), & \text{otherwise},
\end{cases}
\label{eq:verification}
\end{equation}
where $\mathcal{E}$ denotes the set of detected violations together with the corresponding operations, atoms, or computational stages.

The verifier does not perform general quantum-circuit equivalence checking. Instead, it checks whether $\widehat{\mathcal{M}}$ preserves the logical operations and dependencies represented by $\mathcal{C}_{\mathrm{ctx}}$ while satisfying the physical constraints specified by $\mathcal{H}$. Specifically, verification covers (i) preservation of circuit operations and dependencies, (ii) validity of atom assignment, SLM--AOD transfers, and movements, and
(iii) hardware-compliant execution of Raman and Rydberg stages.

A candidate is accepted only when $\mathcal{V}(\mathcal{C}_{\mathrm{ctx}}, \widehat{\mathcal{M}},\mathcal{H})=\mathrm{Pass}$. Otherwise, the violation set $\mathcal{E}$ is returned to the agentic mapping stage as structured feedback. At iteration $k$, the failed candidate $\widehat{\mathcal{M}}^{(k)}$ and its violations $\mathcal{E}^{(k)}$ are used to generate a revised candidate:
\begin{equation}
\widehat{\mathcal{M}}^{(k+1)}
=
\mathcal{A}\!\left(
\mathcal{C}_{\mathrm{ctx}},
\mathcal{H},
\mathcal{R},
\mathcal{O},
\Sigma,
\mathcal{E}^{(k)}
\right).
\label{eq:verification_feedback}
\end{equation}
The generate--verify--refine process terminates when a candidate passes verification or a predefined maximum number of attempts is reached.


\subsection{Verification Approach}

The verification conditions introduced above are grouped into three categories:
\begin{equation}
\mathcal{C}_{V} =
\{
C_{\mathrm{logical}},
C_{\mathrm{mapping}},
C_{\mathrm{execution}}
\},
\label{eq:verification_conditions}
\end{equation}
corresponding to logical correctness, atom mapping and movement, and hardware-compliant gate execution, respectively. A candidate mapping passes verification only if all three conditions are satisfied.

\textbf{Logical correctness ($C_{\mathrm{logical}}$).}
The verifier first ensures that every operation in the input circuit is realized exactly once on the corresponding logical qubits in the compiled schedule, with no missing or additional logical operations. It further checks that the execution order preserves the dependencies of the input circuit. For every dependency $(g_i,g_j)$ in the circuit DAG $G_{\mathrm{dep}}$, the scheduled stages must satisfy
\begin{equation}
    T(g_i) < T(g_j),
\end{equation}
where $T(g)$ denotes the execution stage of gate $g$.

\textbf{Mapping and movement ($C_{\mathrm{mapping}}$).}
The verifier tracks the physical atom $a_j$ carrying each logical qubit $q_i$ and its location throughout the compilation. Initially, every logical qubit must be mapped to a distinct atom $\mu_t(q_i)=a_j$ occupying a valid physical location $P_t(a_j)=(\tau,x,y)$ at compilation step $t$, where $\tau\in\{\mathrm{SLM},\mathrm{AOD}\}$ specifies the trap type. Since physical shuttling changes only the atom location, the logical mapping is preserved, i.e.,
\begin{equation}
    \mu_{t+1}(q_i)=\mu_t(q_i),
\end{equation}
while $P_t(a_j)$ is updated according to the corresponding transfer or movement operation. An SLM--AOD transfer of $a_j$ is permitted only if the source location is occupied by $a_j$ and the destination is valid and unoccupied.

\textbf{Gate and stage verification ($C_{\mathrm{execution}}$).}
Finally, the verifier checks whether the operations assigned to each Raman or Rydberg stage can be executed on the current atom configuration. For
every two-qubit Rydberg operation between atoms $a_i$ and $a_j$, their positions must satisfy
\begin{equation}
    d(a_i,a_j) \leq r_{\mathrm{int}},
\end{equation}
where $r_{\mathrm{int}}$ is the supported interaction distance. In addition, simultaneously scheduled operations must satisfy the corresponding blockade
and stage-compatibility constraints of the target architecture.
\section{Experimental Evaluation}
\label{sec:exp}

To evaluate our proposed pipeline, we conducted two series of experiments. In the first series, we compared our shuttling mapping against the state-of-the-art tools available, namely Enola and Atomique~\cite{Enola,Atomique}; these experiments are detailed in Section~\ref{sec:Quality_eval}. In the second series, we examined the performance of different LLMs when employed within the pipeline; these experiments are detailed in Section~\ref{sec:LLM_eval}.

\subsection{Quality of Compiled Circuits}
\label{sec:Quality_eval}

In this experimental evaluation, we compare the fidelity, delay, and number of atom movements of our method against Enola and Atomique on a range of circuits from the QASMBench benchmark suite~\cite{QASMBench}. We select five circuits at random from each of the small, medium, and large categories of the benchmark. For each tool, fidelity and delay are computed using its native equations and parameters~\cite{Enola,Atomique}. For our mapping, fidelity is calculated using the following equation:
\begin{equation}
\mathcal{F} = \underbrace{\mathcal{F}_{\text{gates}}}_{\text{gate errors}} \cdot
\underbrace{\mathcal{F}_{\text{excitation}}}_{\text{Rydberg}} \cdot
\underbrace{\mathcal{F}_{\text{transfer}}}_{\text{atom transfers}} \cdot
\underbrace{\mathcal{F}_{\text{decoherence}}}_{\text{idling}}
\label{eq:fidelity}
\end{equation}

\noindent where each factor is defined as
\begin{align}
\mathcal{F}_{\text{gates}}       &= (f_2)^{g_2}, \label{eq:f_gates} \\[4pt]
\mathcal{F}_{\text{excitation}}  &= (f_{\text{exc}})^{\,|Q|S - 2g_2}, \label{eq:f_exc} \\[4pt]
\mathcal{F}_{\text{transfer}}    &= (f_{\text{trans}})^{N_{\text{trans}}}, \label{eq:f_trans} \\[4pt]
\mathcal{F}_{\text{decoherence}} &= \prod_{q \in Q} \left(1 - \frac{T_q}{T_2}\right). \label{eq:f_dec}
\end{align}

For the delay, we again rely on each tool's native calculation. For our mapping, delay is computed using Equation~\ref{eq:enola_move_time}, which follows the same approach as Enola:
\begin{equation}
\frac{d}{t^{2}} = a = 2750\ \mathrm{m/s^{2}}
\qquad\Longrightarrow\qquad
t = \sqrt{\frac{d}{a}}
\label{eq:enola_move_time}
\end{equation}
 We use Anthropic's Claude Opus 4.8 in agentic mode to carry out these experiments~\cite{anthropic2025claudeopus}.  

\begin{table*}[h]
\centering
\caption{Fidelity, delay, and total atom movement (Manhattan distance) of our method compared against Enola and Atomique on QASMBench circuits.}
\label{tab:results_sec1}
\small
\setlength{\tabcolsep}{8pt}
\begin{tabular}{l c *{3}{r r r}}
\toprule
 & & \multicolumn{3}{c}{\textbf{Ours}} & \multicolumn{3}{c}{\textbf{Enola}} & \multicolumn{3}{c}{\textbf{Atomique}} \\
\cmidrule(lr){3-5} \cmidrule(lr){6-8} \cmidrule(lr){9-11}
\textbf{Circuit} & \textbf{Sch.}
 & $\mathcal{F}$ & Delay & Manh.
 & $\mathcal{F}$ & Delay & Manh.
 & $\mathcal{F}$ & Delay & Manh. \\
 & & & ($\mu$s) & ($\mu$m)
   & & ($\mu$s) & ($\mu$m)
   & & ($\mu$s) & ($\mu$m) \\
\midrule
\multicolumn{11}{l}{\textit{Small}} \\
\midrule
adder\_n4      & alap & 0.9186 & \textbf{436.8} & \textbf{92} & 0.8981 & 2927.8 & 560 & \textbf{0.9360} & 2408.5 & 100 \\
deutsch\_n2    & asap & \textbf{0.9938} & \textbf{0.4} & \textbf{0} & 0.9906 & 413.6 & 48 & 0.9932 & 301.6 & \textbf{0} \\
hs4\_n4        & asap & 0.9731 & \textbf{0.7} & \textbf{0} & 0.9627 & 802.9 & 192 & \textbf{0.9743} & 602.6 & 20 \\
ipea\_n2       & asap & 0.9215 & \textbf{5.4} & \textbf{0} & \textbf{0.9536} & 1970.8 & 240 & -- & -- & -- \\
vqe\_uccsd\_n8 & asap & 0.0000 & \textbf{526872.4} & \textbf{140732} & -- & -- & -- & 0.0000 & 1449544.4 & 232960 \\
\midrule
\multicolumn{11}{l}{\textit{Medium}} \\
\midrule
bigadder\_n18  & alap & 0.0054 & \textbf{11184.8} & 6380 & 0.0472 & 43267.1 & \textbf{5800} & \textbf{0.2497} & 32807.4 & 7580 \\
cat\_state\_n22 & asap & 0.1890 & \textbf{4091.0} & 2512 & 0.2554 & 8547.1 & \textbf{1292} & \textbf{0.7694} & 6321.3 & 5260 \\
ising\_n26     & asap & \textbf{0.6797} & \textbf{285.3} & \textbf{250} & 0.5882 & 4173.4 & 3256 & 0.6499 & 5719.3 & 2530 \\
knn\_n25       & alap & 0.0057 & \textbf{7825.7} & 6986 & -- & -- & -- & \textbf{0.3821} & 18654.8 & \textbf{2260} \\
seca\_n11      & asap & 0.4692 & \textbf{2313.8} & \textbf{1022} & 0.2167 & 26140.0 & 7460 & \textbf{0.4890} & 18661.7 & 2420 \\
\midrule
\multicolumn{11}{l}{\textit{Large}} \\
\midrule
adder\_n118    & asap & 0.0000 & \textbf{30373.4} & 123618 & 0.0000 & 323598.5 & \textbf{121588} & 0.0000 & 158014.6 & 300150 \\
bv\_n30        & asap & 0.1325 & \textbf{4264.2} & 3304 & 0.1988 & 9612.0 & 2466 & \textbf{0.7986} & 5418.4 & \textbf{1390} \\
dnn\_n33       & asap & 0.0380 & \textbf{2628.2} & \textbf{1888} & -- & -- & -- & \textbf{0.1006} & 36414.2 & 21840 \\
qugan\_n71     & asap & 0.0000 & \textbf{13145.7} & \textbf{33000} & -- & -- & -- & \textbf{0.0001} & 79747.9 & 107720 \\
wstate\_n36    & asap & 0.0025 & \textbf{11216.5} & 13152 & 0.0176 & 17854.3 & \textbf{4496} & \textbf{0.3023} & 21069.6 & 12540 \\
\bottomrule
\end{tabular}

\vspace{4pt}
{\footnotesize \raggedright Per circuit, the best (highest) fidelity and the lowest delay and Manhattan distance are shown in \textbf{bold}; ``--'' denotes a circuit the tool could not compile within timeout 120s.\par}

\end{table*}

Table~\ref{tab:results_sec1} summarizes our findings. Across the benchmark, the LLM-based shuttling mapping consistently achieves the lowest delay, and in most circuits also the smallest total atom movement, reflecting the pipeline's tendency to favor compact, movement-efficient schedules. In terms of fidelity, our method performs on par with or better than Enola in the majority of cases, with only a few outliers. Atomique attains the highest fidelity overall, but it does so at the cost of substantially larger delay and Manhattan distance, and it offers very limited configurability. The agentic pipeline, by contrast, matches the deterministic baselines on timing and movement while providing considerably greater flexibility and more opportunity for design-space exploration, without incurring substantial overhead.

\subsection{Agent Reliability and Scalability}
\label{sec:LLM_eval}

In this experiment, we compare the performance of the pipeline when driven by different LLM agents, isolating the effect of the underlying model on synthesis reliability. We evaluate a strong, widely used coding model (Anthropic Claude Opus 4.8) against a lighter model from the same family (Anthropic Claude Sonnet 5) and a model from a different provider (Google Gemini-3.5-flash). Since the shuttling mapping and NA-MLIR synthesis are handled entirely by the agent, the choice of model directly affects both the correctness of the output and the number of attempts needed to reach a valid result.

We therefore use the average number of attempts per circuit as our reliability measure: a value of 1.0 means every circuit in the tier compiled correctly on the first attempt, while higher values reflect circuits that required feedback-driven resynthesis. Each circuit is allowed up to three retries before it is counted as a failure. We report results for the small and medium tiers, which are sufficient to demonstrate the pipeline's robustness across models; the large tier is omitted because the token footprint of these circuits exceeds the context available to the agents, preventing a complete run within a single session.
\begin{table}[h]
\centering
\caption{Pipeline synthesis reliability across models.}
\label{tab:llm_attempts}
\small
\setlength{\tabcolsep}{6pt}
\begin{tabular}{l c c c c}
\toprule
 & & \multicolumn{3}{c}{\textbf{Avg.\ attempts}} \\
\cmidrule(lr){3-5}
\textbf{Tier} & \textbf{\# Circuits} & \textbf{Opus 4.8} & \textbf{Sonnet 5} & \textbf{Gemini} \\
\midrule
Small   & 5  & 1.0 & 1.2 & 1.4 \\
Medium  & 5  & 1.0 & 1.2 & 1.8\textsuperscript{\dag} \\
\midrule
\textbf{Overall} & 10 & \textbf{1.0} & \textbf{1.2} & \textbf{1.6}\textsuperscript{\dag} \\
\bottomrule
\end{tabular}

\vspace{4pt}
{\footnotesize \raggedright \textsuperscript{\dag}One medium circuit (\texttt{multiplier\_n15}) failed to produce a valid NA-MLIR within the three-attempt limit and is counted as three attempts in the average.\par}
\end{table}

Table~\ref{tab:llm_attempts} reports the results of these experiments. Opus 4.8 was the most reliable, producing usable NA-MLIR on the first attempt for every circuit in both tiers (1.0 average attempts). Sonnet 5 also completed all circuits, but required a second attempt on a few, where gate-naming discrepancies flagged by the verifier were corrected once feedback was returned (1.2 average attempts). Gemini 3.5 Flash was the least reliable: it passed all small-tier circuits but needed the full three attempts on several and failed on one medium circuit within the retry limit, giving averages of 1.4 and 1.8 attempts for the small and medium tiers. A clear trend emerges across the three models, in which the average number of attempts decreases as model capability increases, while all three benefit from the corrective feedback provided by the verifier.

Overall, the closed verification loop lets weaker models recover from initial errors through feedback, so model capability manifests mainly as more attempts rather than invalid output, making the pipeline robust to the choice of LLM.
\section{Conclusion}
\label{sec:con}
In this work, we presented a verifiable agentic compilation framework for reconfigurable neutral-atom arrays. The framework uses LLM-based agents to synthesize hardware-aware shuttling mappings and introduces NA-MLIR to explicitly represent logical quantum operations together with atom placement, SLM--AOD transfer, and movement. To address the unreliability inherent in LLM-generated compilation decisions, we incorporated a deterministic verifier that checks logical dependencies, atom mapping and movement, and hardware-compliant execution, with detected violations fed back for resynthesis.

Our evaluation on QASMBench circuits demonstrates that the proposed pipeline can generate valid neutral-atom compilation results and provides competitive trade-offs in fidelity, execution delay, and atom-movement overhead compared with established neutral-atom compilers. The cross-model evaluation further demonstrates the role of deterministic verification in identifying invalid agent-generated outputs and enabling their correction through feedback. These results indicate that combining LLM-based design-space exploration with an architecture-specific intermediate representation and deterministic verification provides a promising direction for hardware-aware neutral-atom compilation.

\makeatletter

\newcommand*\mysize{%
\@setfontsize\mysize{7.8}{8}%
}
\makeatother

\renewcommand\refname{References\vspace{-0.1cm}}

\bibliographystyle{IEEEtran}
\bibliography{bib/Quantum_ref}

\end{document}